\documentclass[10pt]{article}
\usepackage[a4paper,margin=1in]{geometry}
\usepackage{amsmath,amssymb,booktabs,graphicx,caption,enumitem,xcolor}
\usepackage{hyperref}
\usepackage{natbib}
\usepackage{array,tabularx}
\usepackage{lmodern}
\hypersetup{colorlinks=true,linkcolor=black,citecolor=blue,urlcolor=blue}
\setcitestyle{authoryear,round,aysep={,},yysep={;}}
\setlist[itemize]{leftmargin=*,itemsep=2pt,topsep=3pt}
\newcolumntype{Y}{>{\raggedright\arraybackslash}X}
\title{Assessing Reported Mathematical Contributions\\in 719 AI-Generated Manuscripts:\\Difficulty, Proof Architecture, and Formalization Scope}
\author{\parbox{.96\textwidth}{\centering
Jingyang Du$^{1,\dagger}$, Yang Shen$^{2,3,\dagger,*}$, Jinzhi Shen$^{4}$\\[6pt]
\small $^{1}$School of Journalism and Communication, Minzu University of China, Beijing, China\\
\small $^{2}$School of Journalism and Communication, Tsinghua University, Beijing, China\\
\small $^{3}$College of AI, Tsinghua University, Beijing, China\\
\small $^{4}$[Affiliation to be confirmed; Jinzhi Shen's English name is provisional.]\\[5pt]
\small $^{\dagger}$Jingyang Du and Yang Shen contributed equally to this work.\\
\small $^{*}$Corresponding author: Yang Shen (\href{mailto:124739259@qq.com}{124739259@qq.com})\\
\small ORCID: Yang Shen \href{https://orcid.org/0000-0003-4814-9018}{0000-0003-4814-9018}
}}
\date{}
\begin{document}
\maketitle

\begin{abstract}

AI-generated mathematical manuscripts require evaluation beyond the prominence of their claims: the difficulty of the stated objectives, the mechanisms added by the proof route, and the extent of formalization need separate assessment. We present a report-based synthesis of 719 manuscripts in the OpenAI mathematics collection, covering 372 result families and 17 disciplines. Ziyor is included in the research-workflow description, with its specific analytical tasks pending author confirmation. The assessment distinguishes mathematical difficulty, dominant methodological contribution, proof architecture, and correspondence with published formalization scopes. The reported difficulty distribution contains 3 specialized-research, 159 advanced-frontier, and 452 major-problem manuscripts; 105 remain unclassified. Dominant contributions comprise 6 quantitative or scope refinements, 148 interface recombinations, and 452 construction or closure mechanisms, with 113 unclassified and none coded as routine combinations. Forty-two reports contain named comparisons of mathematical strategies. Formalization scopes are reported to match selected core conclusions for 295 manuscripts, partially match 56, primarily concern supporting results for 19, and explicitly exclude core targets for 6; correspondence is unclear for 99 and no family note is recorded for 244. The resulting synthesis highlights structural preservation, parameter control, and passage to limits as recurring proof obligations. Aggregate arithmetic is internally consistent, but independent record-level replication, expert calibration, and formal-proof checking remain separate requirements; these classifications do not establish theorem correctness or historical novelty.

\end{abstract}


\noindent\textbf{Code and data:} Primary collection: \url{https://github.com/openai/math}. Manuscript-level annotations and the original statistical analysis code are required to reproduce the reported classifications; they are not included in the present source package.

\noindent\textbf{Research provenance:} This study concerns analysis of an existing mathematics collection. The role of Ziyor in that analysis is to be specified in Section~\ref{sec:ziyor}; the manuscript does not attribute generation of the underlying mathematical results to Ziyor.

\section{Introduction}

The large-scale generation of research manuscripts extends the evaluation of AI mathematics beyond solving individual problems to assessing the substance and contribution of a body of research. The OpenAI collection contains 719 mathematical manuscripts spanning seventeen disciplines, including number theory, geometry, analysis, probability, logic, and theoretical computer science. It includes principal papers addressing major open questions alongside auxiliary theorems, special cases, reductions, and applications. Evaluating this collection requires asking how difficult the objectives are, how the proofs are organized, where the methods add something substantive, and which conclusions the formalization evidence actually covers.

Mathematical difficulty does not increase monotonically with the prominence of a title or the length of a proof. A manuscript associated with a famous conjecture may establish only a conditional branch; a more specialized paper may require a new infinite-dimensional construction or a delicate uniform estimate. Methodological innovation can also occur between established tools. Converting the output of one theorem into a valid input for another theory, eliminating circular parameter choices, or constructing an object that preserves all constraints in a limit can extend what a proof strategy can achieve.

Mathematical style provides another perspective on these differences. We use style to mean a proof strategy: progressively satisfying constraints by oscillatory correction, deriving a combinatorial conclusion through inverse theorems and density increments, or constructing an isomorphism through deformation and structure preservation. Style appears in the choice of objects, the organization of techniques, and the order of argument.

This study synthesizes the reported content analysis of the review reports corresponding to 719 manuscripts. It examines the difficulty levels visible in the manuscripts, the proof steps on which AI judgments should depend, the locations where combinations of existing methods produce additional constructions or mechanisms, and the affinities between these routes and named mathematicians' proof strategies. We also compare Lean formalization scopes at the level of propositions, distinguishing main results, supporting statements, and applications.

The paper makes three contributions at the level of report-based assessment:
\begin{enumerate}[leftmargin=*]
\item It separates reported mathematical difficulty, dominant methodological contribution, and proof architecture, preserving unclassified cases rather than treating missing explanations as negative results.
\item It synthesizes the reported corpus distributions and case-level proof obligations, while distinguishing manuscript counts from family-equal weighting.
\item It compares selected informal targets with published formalization scopes and identifies the evidence needed for reproducible, independently calibrated assessment.
\end{enumerate}
These contributions concern the organization and interpretation of reported evidence; they do not establish the correctness or historical novelty of the underlying mathematical claims.

\section{Related work and analytical framework}

AI mathematics research uses several distinct forms of verification. AlphaGeometry combines a language model with symbolic reasoning, constraining Euclidean geometric deductions through structured rules \citep{alphageometry}. AlphaProof uses feedback from a formal environment for reinforcement learning and test-time adaptation, connecting proof search to checkable target statements \citep{alphaproof}. FunSearch generates programs and uses an evaluator to select mathematical constructions and algorithmic proposals \citep{funsearch}. These approaches show that the meaning of generative performance depends on the task and its feedback mechanism. A program's evaluation score, a formal proof of an olympiad problem, and a judgment of a research manuscript's contribution cannot be directly converted into one common measure.

Lean 4 provides an interactive theorem prover and extensible programming environment, while mathlib supplies shared infrastructure for formal mathematics \citep{lean4,mathlib}. A formal proof offers a precise statement and a checkable derivation. A natural-language paper, however, often contains several levels of conclusions. Verification of a supporting lemma is distinct from verification of the main theorem and its applications. Formalization coverage is assessed proposition by proposition, comparing objects, assumptions, quantifiers, and the strength of the conclusion.

Research manuscripts additionally require evaluation of their mathematical content. We treat difficulty, methodological innovation, and proof style as related but noninterchangeable dimensions. Difficulty concerns the obstacles that must be overcome to achieve the objective. Innovation concerns the objects, estimates, or connecting mechanisms added beyond the established components. Style concerns how those components and additions are organized into a proof. Established tools can support a very difficult objective, while a new construction can serve a narrower claim. Resemblance to a classical mathematician's strategy does not imply an absence of innovation.

\section{Corpus and methods}

\subsection{Analytical target and evidence boundary}

The primary question is what a report-based assessment can establish about the difficulty, methodological structure, and formalization scope of a collection of AI-generated manuscripts. The estimand is the distribution of recorded classifications within the stated corpus, rather than the proportion of correct proofs, the rate of historical novelty, or the general performance of an AI system. A high difficulty code describes the reported proof burden; it does not certify that the burden has been discharged. Likewise, an innovation code describes an attributed methodological addition, not a priority determination.

The synthesis retains the aggregate results and mathematical case descriptions of the underlying analysis. The record-level coding table, full report compilation, coding prompts and model versions, and original analysis program are not distributed with this manuscript. Consequently, arithmetic consistency of reported aggregates can be checked, but individual assignments and family-equal estimates cannot be independently reconstructed from this package. Case discussions below describe reported proof obligations and proposed mechanisms, rather than new proofs of the underlying claims.

\subsection{Ziyor and the research workflow}
\label{sec:ziyor}

Ziyor is the system name used in this manuscript. Its role must be described separately from the provenance of the OpenAI mathematics collection and from the authors' assessment of the reports. The available aggregate analysis establishes that the coding workflow was AI-assisted, but does not identify which operations were performed by Ziyor or document its configuration. Accordingly, no specific coding, discovery, verification, or performance result is attributed to Ziyor here without further documentation.

\noindent\textbf{Author confirmation required:} [Specify Ziyor's actual tasks in this study, the input materials it received, its outputs, system/model version and dates, and the checks performed by the human authors. Identify whether its role covered report reading, claim extraction, coding, scope comparison, synthesis, manuscript drafting, or another task. Retain only tasks actually performed.]

A completed role statement should connect each attributed task to a retained input, output, and review record. It should distinguish AI-generated suggestions from accepted annotations and should not describe re-reading within one AI-assisted workflow as independent validation. No controlled comparison of this workflow with and without Ziyor is reported, so the present manuscript does not estimate a causal improvement due to the system.

\subsection{Corpus and reported coding procedure}

The study concerns 719 manuscripts in the public OpenAI mathematics collection and their corresponding review reports, organized into 372 result families and 17 disciplines \citep{openai2026collection}. The content materials are the Chinese report compilation assembled on 7 November 2026, supplemented by abstracts and formalization scope notes from the same public collection. The unit of analysis is the individual manuscript: overarching theorems, local results, reductions, and applications within one family are coded separately. The underlying analysis describes examination of every report for the research objective, difficulty evidence, methodological addition, proof style, and formalization scope. Cases in the main text explain concrete mechanisms within the full-corpus distributions. The analysis concerns manuscript claims and proof routes as presented in the reports.

Content coding was AI-assisted. Manuscript-level judgments were followed by a further reading of boundary records and named style comparisons, with revisions under the same criteria. Both stages form a single AI-assisted analytical workflow.

For each report, objects, assumptions, quantifiers, and the objective are identified before the decisive bottleneck is extracted from the described proof route. D1 denotes specialized research with comparatively concentrated obstacles in a restricted setting. D2 denotes advanced frontier research requiring substantial work that general tools do not directly provide. D3 denotes major-problem research involving decisive cross-theoretical construction, full-range control, or infinite processes. U denotes unclassified difficulty: these reports describe objectives, conditions, or review stages without developing the decisive derivations.

Dominant methodological contributions are coded as R, routine use or combination within established applicability; E, quantitative or scope refinement at new parameters or over a stronger range; I, nontrivial interface recombination through added transformations, reductions, or parameter coordination; M, construction or closure mechanisms in which an auxiliary object, control quantity, or iterative arrangement carries a central obstacle; or U, unclassified contribution. Each manuscript has one dominant type, alongside records of inherited tools and specific additions. The category identifies the step carrying the principal mathematical obstacle.

Style comparison concerns auxiliary objects, modes of progress, and proof organization. Where the analysis proposes a technical comparison with classical work, the record names mathematicians, identifies similarities, and explains meaningful differences. The other records describe the method architecture, derivation order, or research objective presented in the report.

The underlying analysis describes recording AI judgment evidence manuscript by manuscript through claim decomposition, parameter order, preservation of structure, decisive connections, and applicability of external results. Reported calculations, reviews, and revisions provide the material for comparing how these judgments were formed. Independent cross-model comparison is planned as a subsequent experiment.

Formalization analysis compares manuscript objectives with mathematical statements in 242 public scope notes \citep{openai2026comparator,openai2026formalization,openai2026scopes}. The categories are selected core conclusion matched, partial claims matched, primarily supporting results, unclear correspondence, no family scope note, and core target explicitly excluded. Supporting results include auxiliary lemmas, candidate objects, and related conclusions from another manuscript in the family. Partial matches require explicit correspondence to a direction, parameter range, or conclusion of the principal claim. A core match means that the selected principal mathematical statement is included in the published scope. Additional uncovered claims are recorded separately. Implication from a stronger statement is accepted only when the note explicitly identifies the manuscript and the objects and assumptions agree. Lean was not rerun in this study.

All manuscript-level percentages use 719 manuscripts as the denominator, retaining unclassified difficulty, unclassified contribution, and unclear-correspondence records. To assess the influence of companion-manuscript counts, a second distribution gives each manuscript the reciprocal of its family's size as weight and normalizes over 372 families. This represents choosing a family uniformly and then choosing a manuscript within it uniformly. For category $c$, the manuscript share and family-equal share are
\[
\widehat p_c=\frac{1}{719}\sum_{i=1}^{719}\mathbf{1}(z_i=c),\qquad
\widehat q_c=\frac{1}{372}\sum_{f=1}^{372}\frac{1}{n_f}\sum_{i\in f}\mathbf{1}(z_i=c),
\]
where $n_f$ is the number of manuscripts in family $f$. These definitions retain unclassified records in both denominators. The statistics are descriptive. The distributions describe this finite corpus, with related manuscripts retained within their families.

\section{Results}

\subsection{Corpus structure and assessability}

The 719 manuscripts belong to 372 result families. Of these, 205 contain one manuscript and 167 contain more than one; the largest family contains fourteen. Theoretical computer science has the largest number of families, forty. Probability and statistical mechanics has the largest number of manuscripts, 105, followed by algebraic and complex geometry with 86 and theoretical computer science with 73. Probability and statistical mechanics accounts for 7.8\% of families but 14.6\% of manuscripts. Counting papers therefore gives more weight to disciplines with numerous companion manuscripts.

\begin{figure}[tbp]
\centering
\includegraphics[width=.94\linewidth]{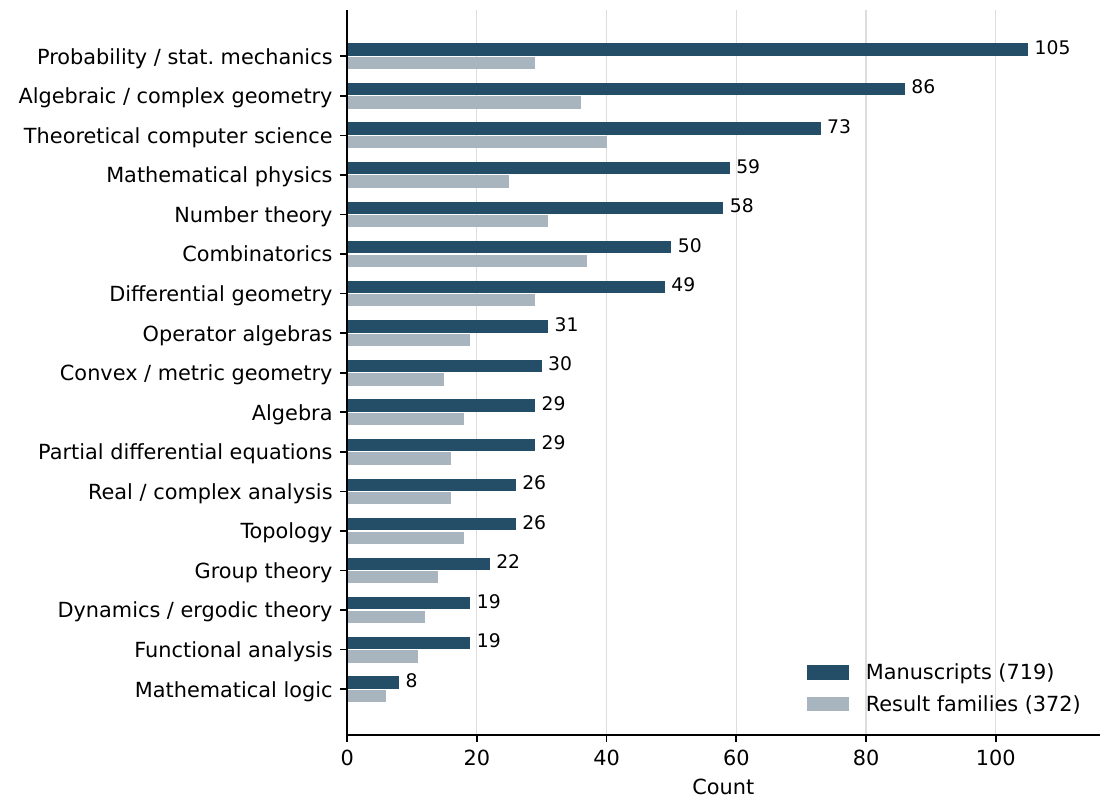}
\caption{Manuscript and result-family counts by discipline. The two units describe the size of the textual collection and its organization around related research questions, respectively.}
\label{fig:disciplines}
\end{figure}

Of the 719 reports, 105 have both unclassified difficulty and unclassified contribution. These reports record research objectives, conditions, review handoffs, acceptance recommendations, or file inventories. Their official abstracts identify the objectives, and public formalization statements can be matched separately. Thus a manuscript with an unclassified contribution can still have a clearly identifiable formalization target.

Manuscripts within one family also carry different tasks. In primitive-root research, an unconditional single-base result and a multiple-base result depending on four analytic inputs have different proof burdens. In work related to Kuga--Satake, algebraization for all CM objects, constructions in a restricted quadratic setting, and reductions retaining the existence of an algebraic correspondence are different objectives.

Two records are described as having identifiable report-to-target correspondence issues, including a monodromy report on special quasi-projective varieties that incorporates other conditional results, and unresolved identity between finite-entropy and zero-entropy counterexamples. These records retain the official-abstract targets, with unclassified difficulty and contribution. Their overlap with the 105 unclassified records must be resolved in the manuscript-level data; they are not added to the aggregate totals reported here.

\subsection{Mathematical difficulty and its technical sources}

The full distribution contains 3 D1 manuscripts (0.4\%), 159 D2 manuscripts (22.1\%), 452 D3 manuscripts (62.9\%), and 105 manuscripts with unclassified difficulty (14.6\%); Table~\ref{tab:difficulty} also gives family-equal percentages. The grades follow the technical bottlenecks of the reported objectives.

\begin{table}[tbp]
\centering
\caption{Mathematical difficulty across all 719 manuscripts.}
\label{tab:difficulty}
\begin{tabularx}{\linewidth}{@{}Yrrr@{}}
\toprule
Difficulty & Count & Manuscript share & Family-equal share \\
\midrule
D1: specialized research & 3 & 0.4\% & 0.4\% \\
D2: advanced frontier & 159 & 22.1\% & 13.3\% \\
D3: major problem & 452 & 62.9\% & 71.0\% \\
U: Unclassified difficulty & 105 & 14.6\% & 15.3\% \\
\bottomrule
\end{tabularx}
\end{table}

A prominent feature of the D3 cases is the need to preserve the same structure across several objects or scales. In the Milne rationality case, the objective is not merely to obtain rational values separately in several cohomology theories. For fixed geometric data, the same rational number must arise in every prime-to-$p$ \emph{\'etale} realization and in crystalline cohomology, including $p=2$. The report's CM transport, common quasi-isogeny, and intersection-number normalization carry this compatibility requirement. The free group factor case likewise requires more than constructing freely distributed generators. The passage from initial trace identities to an actual operator flow must obtain surjective automorphisms and then ensure that the limiting generators generate the entire algebra. A trace-preserving embedding, preservation of free distributions, and a surjective isomorphism are different conclusions. The boundary disk-embedding case in dimension four converts arbitrary boundary fillings into deformation data and passes through algebraic replacement and reduction in characteristic, while requiring a nonzero pairing to remain in the same Frobenius--Koszul complex. Although these cases lie in arithmetic geometry, operator algebras, and topology, their difficulty has a common source: the decisive mathematical object must survive each transformation.

A second source is extending locally effective estimates to all parameters or to an infinite process. The quasi-Riemann hypothesis case allows the starting threshold to depend on the target $L$-function, but the exponent margin excluding zeros must be uniform over the family. Nonuniform improvement for individual targets does not yield a fixed zero-free half-plane. In the relativistic Vlasov--Maxwell case, directional estimates, particle occupation, signed force integrals, and receiver acceleration must be connected in sequence. The bootstrap must close after angular and scale summation so that finite-time momentum blow-up is excluded. The claim provides a bound on every finite time interval, rather than a bound uniform over infinite time. In the quantum Heisenberg ferromagnet case, finite-volume magnetization tails do not finish the argument: the same state selected by a small field must satisfy the zero-field KMS condition. The technical burden lies in preserving the final quantified conclusion through the required order of estimates and parameter choices.

A third source occurs at critical constants, regularity thresholds, and rigidity endpoints. The irrationality-exponent case for $\pi$ seeks, for every $\nu>2$, to exclude exceptional approximations with all sufficiently large denominators. Its weighted jet interpolation and upper and lower determinant estimates must retain a strict contradiction when dimension is chosen before height. The Hellinger contraction case covers all dimensions, arbitrary Boolean output bias, and the full correlation-parameter range. The report connects asymmetric dimension induction with a calibrated semigroup energy, separately controlling the central band, bias endpoints, and complete spectral tail. Its D3 classification reflects universal control of the exact contraction inequality within this paper; the information-theoretic consequence is also derived there. The smooth isometric immersion case instead has a regularity endpoint. A local planar construction or a $C^1$ isometric immersion does not settle smooth immersion of a closed surface into four-dimensional Euclidean space. Preservation of normal geometry and convergence at every derivative order address precisely that obstacle. The difficulty judgment for this report rests mainly on its recursive estimates, initial construction, and the requirement to preserve normal geometry through iteration.

D2 cases show that restricted objectives can still require substantial mathematics. In the sixth-symmetric-power Foulkes case, the essential step places all large parameters in a stable range and reduces the remaining partitions to a complete finite tail. The structural reduction gives the tens of millions of coefficient calculations a defined proof role in checking the finite tail. The construction of $V(4)$ at the prime 1009 fixes both prime and height, but still has to exclude all potential differential targets in the relevant spectral sequences. Finite algebraic identity checks cannot replace this topological obstruction analysis. The local Penrose inequality studies small perturbations of a specified solution branch, yet the quadratic deficit has a four-dimensional kernel. The argument must proceed to fourth order and exclude nonradial null directions.

Other D2 contributions create a channel across scales or objects. The four-row permanent case goes beyond a local inequality near $S_4$: positive kernels, representation-dimension budgets, and tree recursion carry the result to genuine forward shuffle iteration for every $N=2^d$. Its difficulty is assessed against that full mixing conclusion. The finite-instruction shear-flow case realizes machine rules as a smooth flow on entire closed rectangles and controls trajectories at every intermediate time. A fixed particle's entry into an observation strip must correspond exactly to halting. The obstacle is an effective realization and observability equivalence, rather than global regularity of an unforced fluid equation. The conditional Kuga--Satake reduction retains the existence of an initial nonzero algebraic correspondence. Its contribution and difficulty lie in reconstructing the full specified tensor from that input, handling multiplicities and specialization; they do not amount to an unconditional resolution of the entire conjecture.

Two illustrative D1 cases are finite-cylinder approximation and midpoint lenses in a tree-segment space. The former uses two-scale grids and frozen derivatives to control covering cost for arbitrary compact label sets. The latter uses atomic representations and boundary cancellation to obtain tail estimates for a specified tree norm. Their decisive obstacles are comparatively concentrated and can be decomposed within a definite model, local structure, and error mechanism.

Conditionality and evidential detail affect judgment in different ways. The K\"ahler abundance manuscript explicitly assumes logarithmic Iitaka subadditivity; the circle-domain rigidity manuscript retains a removability condition on the boundary; and the $L^2$ Einstein gap manuscript accepts a companion classification assumption. The reports present these conditional targets and their interfaces; the midpoint-lens and smooth-immersion reports also describe specific construction steps. The conditional abundance, circle-domain rigidity, and Einstein-gap reports do not develop the decisive estimates or constructions, and their difficulty remains unclassified. The midpoint-lens splitting algorithm and the isometric-immersion recurrence and initial construction still expose identifiable difficulty evidence.

Algorithmic quantifiers and computational models provide further sources of difficulty. The trace-reconstruction lower bound addresses every fixed positive success probability; one pair of inputs close in total variation does not suffice at low success probabilities. Independent hard blocks and posterior arguments therefore have a distinct role. Discrete Fourier transform research separates nonuniform circuit savings on an unbounded subsequence from a single algorithm for every length. The latter also accounts for scalar preparation, addressing, and scheduling. Both involve asymptotic statements, but they must preserve different objects and cost models.

\subsection{Evidence underlying AI judgments and their different conclusions}

The discriminating content of the reported AI judgments lies in quantifiers, transformations, and the applicability of external inputs. What distinguishes them is whether a report explains which step produces which object and whether essential conditions persist.

The Milne rationality case illustrates claim decomposition. The main proposition requires the same rational number to give pairing values in different cohomological realizations. The problem is not to find a separate local solution for each realization, but to unify them through the same algebraic quasi-isogeny and rational intersection number. The report checks the intersection matrix and projection formula, and separates the rationality conclusion from algebraic specialization deduced using another manuscript.

The zero-free half-plane case further shows that the positions of parameter quantifiers change the conclusion. Target $L$-functions may have different conductors, starting heights, and estimate constants. The exponent margin that excludes zeros uniformly to the left must nevertheless hold across the family. The report makes this distinction concrete through a common Mellin signal, complementary moment estimates, and the final order of parameter selection. This explains why a separate small improvement for each target is insufficient for a uniform zero-free region. It also avoids demanding a uniform starting threshold that the theorem does not require.

The irrationality-exponent case for $\pi$ produces a different assessment outcome. The report records full row rank of finite interpolation matrices at three sizes, while the central proposition requires a weight threshold chosen independently of the interpolation centers and uniformity between the geometric construction and determinant limits. These calculations support finite instances without discharging the universal proof obligations. The report retains a conditional assessment, identifying geometric external interfaces and asymptotic determinant estimates as the remaining concerns.

The free group factor case distinguishes preservation of moments and distributions, existence of an embedding, surjectivity, and generation of the entire algebra. The report proposes solving the same differential equation backward in the image algebra and applying uniqueness to establish surjectivity. It separately proposes controlling convergence of generators while approximating dense targets to obtain generation of the whole original algebra. In the Vlasov--Maxwell case, the analogous questions are whether signed cancellation survives full scale summation and whether parameters can be selected in an order that satisfies the continuation criterion.

A report concerning geometric Langlands initially treated an unsuccessful citation lookup as evidence that a theorem did not exist, then withdrew that judgment after rereading the source. This record distinguishes evidence-retrieval failure from a defect in the original argument.

\begin{table}[tbp]
\centering
\caption{Decisive distinctions in AI judgments and the conclusions they support.}
\label{tab:judgments}
\begin{tabularx}{\linewidth}{@{}>{\raggedright\arraybackslash}p{.19\linewidth}YY@{}}
\toprule
Case & Object of judgment & Concrete assessment \\
\midrule
Milne rationality & Compatibility across realizations and dependencies of consequences & Rationality and algebraic specialization require separate assessment. \\
Zero-free half-plane & Family-wide exponent versus target-dependent threshold & Parameter order determines support for a uniform zero-free region. \\
Irrationality exponent of $\pi$ & Finite full rank versus uniform interpolation and asymptotics & Finite cases are supported; the overall assessment retains conditions. \\
K\"ahler abundance & Explicit assumptions versus external interfaces & An assumption of a conditional theorem is not itself a proof error. \\
Free group factors & Distribution preservation, surjectivity, and generation & The latter two require arguments beyond trace preservation. \\
Vlasov--Maxwell & Signed estimates, scale summation, and continuation & Uniform control and an exact match to continuation hypotheses are both needed. \\
\bottomrule
\end{tabularx}
\end{table}

Recognition of quantifiers, identification of connecting steps, generalization from local calculations, and separation of principal results from consequences provide concrete targets for a future independent cross-model experiment.

\subsection{Types and locations of methodological innovation}

Dominant contribution coding yields 0 routine combinations, 6 quantitative or scope refinements, 148 interface recombinations, 452 construction or closure mechanisms, and 113 unclassified contributions (Table~\ref{tab:innovation}). I and M together account for 600 manuscripts, or 83.4\% of the census. Coding the dominant contribution identifies the principal added step, without counting the proportion of old and new steps in an entire proof.

\begin{table}[tbp]
\centering
\caption{Dominant methodological contributions across all 719 manuscripts.}
\label{tab:innovation}
\begin{tabularx}{\linewidth}{@{}Yrrr@{}}
\toprule
Contribution type & Count & Manuscript share & Family-equal share \\
\midrule
R: routine combination & 0 & 0.0\% & 0.0\% \\
E: quantitative or scope refinement & 6 & 0.8\% & 0.6\% \\
I: interface recombination & 148 & 20.6\% & 17.2\% \\
M: construction or closure & 452 & 62.9\% & 66.1\% \\
U: Unclassified contribution & 113 & 15.7\% & 16.1\% \\
\bottomrule
\end{tabularx}
\end{table}

The first prominent form of added content is a tailored control quantity. The dyadic triangular Hilbert model uses $\operatorname{Tr}(P^{3/2})$ as a matrix energy. A Hessian midpoint gap controls local trilinear terms, after which dyadic conditional expectations permit telescoping summation. The nonnegative Hessian gaps control the local trilinear terms, and their sum is bounded by a global energy difference. The Hellinger contraction manuscript uses a nonlinear concave function and seventeen polynomial certificates to encode inequalities needed for induction on dimension, together with spectral diffusion, a first-failure continuation argument, and separate bias regimes. These devices cover arbitrary Boolean output bias rather than mechanically tensorizing a symmetric case. In both examples, designing the auxiliary function can be a principal contribution.

A second form specifically handles degenerate directions or accumulating errors. The local Penrose argument writes the quadratic deficit as a sum of squares and identifies its complete four-dimensional nullspace. Positivity at quadratic order cannot resolve directions in that nullspace. The proof therefore requires changes of charts, transport of boundary data, and a fourth-order area calculation. A degree-two projection turns the equality condition for a nonzero dipole mode into an identity incompatible with decay. The smooth isometric immersion manuscript also faces losses of high derivatives and normal geometry: its report gives an initial construction and recursive estimates, while full smooth convergence and propagation of normal geometry remain undeveloped, so its dominant contribution is unclassified. Vlasov--Maxwell faces source-denominator singularities in the field representation, complete dyadic summation, and the Coulomb tail.

A third form converts an existence design into an actual object satisfying multiple constraints. The characteristic-two direct-finiteness manuscript first constructs local identities in finite affine geometry while preserving degree and large girth. It transports them into a group algebra through local group embeddings, then uses corners and matrix units to compress matrix one-sided inverses into scalar one-sided inverses. Obtaining $UT=I$ is insufficient: the defect in the reverse product must remain nonzero through these transformations. The finite-instruction shear-flow manuscript has a similar property-preservation requirement. Machine rules must be globally reversible, radix encoding must work on entire closed rectangles rather than only a symbolic Cantor set, and the shear construction must avoid interference between source and target regions. Both constructions preserve a decisive property through changes of mathematical objects.

A fourth form coordinates initially incompatible interfaces. In the Milne rationality report, two transport routes satisfy different constraints and must ultimately produce the same rational intersection number across prime-to-$p$ and crystalline realizations after fixing a prime of good reduction. This compatibility concerns different realizations of a fixed reduction; it does not require all primes to share one set of data. The symmetric Mahler manuscript converts Stokes mass into probabilities satisfying geometric constraints. The diluted spin-glass manuscript connects perturbation identities, three-replica concentration, and a whole-tree trial encoding to obtain matching variational bounds. These are nontrivial interface recombinations.

Contribution types also have different domains of validity. The conditional Kuga--Satake reconstruction retains an initial nonzero algebraic correspondence; the K\"ahler abundance report retains logarithmic Iitaka subadditivity and focuses on theorem conditions and interfaces, with an unclassified contribution. Under the continuum hypothesis, the categoricity-threshold counterexample refutes a specified threshold, not eventual categoricity itself. The sixth-power Foulkes manuscript combines low-parameter certificates with structural propagation to large parameters. Its contribution is infinite-parameter coverage for a particular symmetric power, supported by the structural propagation step. The $L^2$ Einstein gap manuscript has an identifiable entropy--noncollapse--Einstein-limit architecture, but its report mostly supplies sections and proof fragments and retains a classification assumption. Its dominant contribution remains unclassified.

The visible additions thus often consist of a control quantity, a property-preserving construction, or a cross-tool interface within an established mathematical tradition.

Three-machine unit-job scheduling requires more than applying dynamic programming to precedence constraints: every feasible schedule must admit a boundary-compatible description of controlled complexity. History flattening and a shared cutoff walk support completeness of enumeration. The two-approximation for shortest common superstrings instead organizes construction around a connection budget, stratifying by primitive period and paying for connections with budget released from target blocks. Both use established algorithmic tools, while the reported additions establish coverage of every admissible input under one global budget.

Interface recombination and construction can be neighboring categories. Recovery for $k$-median with a small number of bad-cluster proxies coordinates radius menus, budgets, and payments in the same execution; compatibility is central. The discrete Fourier transform tensor scheme instead builds a mechanism from strict finite-kernel savings, sector synchronization, and uniformization.

\subsection{Technical comparisons with mathematicians' styles}

The underlying report analysis records named comparisons with mathematicians or shared traditions for 42 of the 719 manuscripts. The remaining 677 records describe method architectures, derivation order, or the research objectives presented in the reports. Visible organizations include structural transport, precise estimates, progressive construction, and finite-to-infinite passage; no single style represents the collection.

Representative methodological traditions occur as follows: Deligne--Milne in 3 manuscripts; Laurent in 3 manuscripts; Aizenman--Nachtergaele in 7 manuscripts; Panchenko--Talagrand in 3 manuscripts; Gowers in 2 manuscripts; Nash in 1 manuscript; Guionnet--Shlyakhtenko in 1 manuscript. One manuscript can involve several traditions, and companion papers can share a proof architecture.

The smooth isometric immersion manuscript has a clear affinity with Nash's strategy. Its report describes decomposition of the metric defect, rank-one increments, high-frequency oscillation, and smoothing. These operations parallel the organization of the classical constructions \citep{nash1954,nash1956}. The manuscript claims that every closed smooth Riemannian surface admits a smooth isometric immersion into $\mathbb{R}^4$, without an orientability assumption. The distinction lies in the target regularity and the iterability conditions needed to reach that global conclusion. Oscillation can reduce metric error while amplifying higher derivatives and damaging the normal geometry required at the next step. The report lists mode equations, finite correctors, and propagation of normal-geometric conditions as the steps intended to carry that additional burden. The report does not develop full smooth convergence and normal-geometric propagation, so its contribution remains unclassified. The initial short immersion, positive rank-one decomposition, and recursive estimates supply the structural basis for the Nash comparison.

The arithmetic-progression manuscript resembles Gowers's strategy of structure extraction and density increment \citep{gowers2001}. An insufficiently uniform set yields structured information, followed by an increase of density on a suitable substructure. The difference lies in the complexity of that local structure and the losses incurred on returning to the original problem. Uncontrolled dimension, rank, or localization errors at each extraction step would prevent the classical framework from delivering the claimed quasipolynomial bound. The report's dimension-independent patch rank, anisotropic rank reduction, and exact global return operate at this point. The affinity lies in the proof architecture; the addition lies in mechanisms controlling its internal losses.

The simple Lebesgue spectrum manuscript on the three-torus uses staged spectral-block construction. Low-Hellinger blocks, exact whitening, and preservation of old Laurent-polynomial approximations control spectral distribution and limits; cyclicity on the entire $L^2$ space remains a separate requirement.

The symmetric Mahler manuscript resembles Nazarov's work in converting complex-analytic quantities into volume information in convex geometry \citep{nazarov2012}. The particular techniques differ: Nazarov's classical proof uses Bergman kernels and H\"ormander's method, while the report describes transformations among holomorphic Stokes mass, feasible probabilities, and simplex-volume integrals. The essential interface requires a quantity from the analytic side to satisfy the probability constraints needed by the geometry, while retaining information for equality analysis. Common witnesses, median structures, and Hansen--Lima structures carry the equality analysis within this interface.

The free group factor manuscript can be compared with Guionnet--Shlyakhtenko free transport through invertible changes of noncommutative variables and comparison of their generated algebras \citep{guionnetshlyakhtenko2012}. Classical free monotone transport treats analytic small perturbations of self-adjoint semicircular variables at fixed rank. The report instead organizes free Haar unitaries, actual flows, and comparison across ranks. Its additional obligations are to pass from formal or local preservation of distributions to surjectivity of an actual flow, and then to generation of the entire target algebra. Backward flows, Catalan moments and spectral truncation, and adaptive full generation serve these distinct purposes.

Although the zero-free half-plane manuscript is framed as a quasi-Riemann hypothesis, the report's organization resembles Heath-Brown's analytic number theory around cubic sums, sieve estimates, and moments \citep{heathbrown2000}. The irrationality-exponent manuscript for $\pi$ instead resembles Michel Laurent's interpolation-determinant strategy and arithmetic--analytic comparison \citep{laurent1994}. In the former, inverse second moments and centered fourth moments on the same Mellin signal must close in an ordered bootstrap. In the latter, multi-center jet interpolation must have a uniform weight threshold and surjectivity. Both employ mature tools, while compatibility conditions and parameter order bear much of the additional difficulty.

The Milne rationality manuscript follows the transport, decomposition, and realization comparison associated with Deligne--Milne Hodge theory \citep{milne2020}. The diluted spin-glass case uses cavity structures, perturbation identities, and hierarchical trial distributions in a manner comparable to Panchenko--Talagrand methods \citep{panchenko2013,panchenkotalagrand2004}. The Cannon-modulus argument first establishes quantitative boundary control and then enters a uniformization procedure, resembling the boundary-geometric route of Bonk--Kleiner \citep{bonkkleiner2001}. The Heisenberg magnetization manuscript converts quantum states into random-loop geometry, allowing comparison with the representation strategy of Aizenman--Nachtergaele \citep{aizenmannachtergaele1994}. Classical results for particular quantum chains do not directly transfer to the different model in the report, and an existing uniformization theorem does not replace a uniform modulus bound for a general boundary.

The finite-instruction shear-flow manuscript resembles Moore's embedding of computation in dynamical systems \citep{moore1990}. Machine rules are converted into a reversible recorder, symbolic sequences are encoded as affine maps on separated rectangles, and seven-stage shears implement continuous trajectories. The claimed Navier--Stokes realization uses a deliberately designed force $f=U_t-\nu\Delta U$, with a velocity field whose self-advection term vanishes. This locates the contribution in computability within a forced fluid system, not in a blow-up construction or global-regularity proof for the unforced equation. The characteristic-two direct-finiteness manuscript organizes its proof through a finite-geometry--group-theory--group-algebra chain; the local Penrose manuscript centers on fourth-order degenerate variational analysis. Both follow mixed methodological routes.

\subsection{Relations between difficulty and contribution type}

The full cross-tabulation contains 79 interface recombinations and 370 construction or closure mechanisms among 452 D3 manuscripts; the corresponding D2 counts are 67 and 82 among 159. The U row and column retain unclassified difficulty and unclassified contributions, respectively.

\begin{figure}[tbp]
\centering
\includegraphics[width=.92\linewidth]{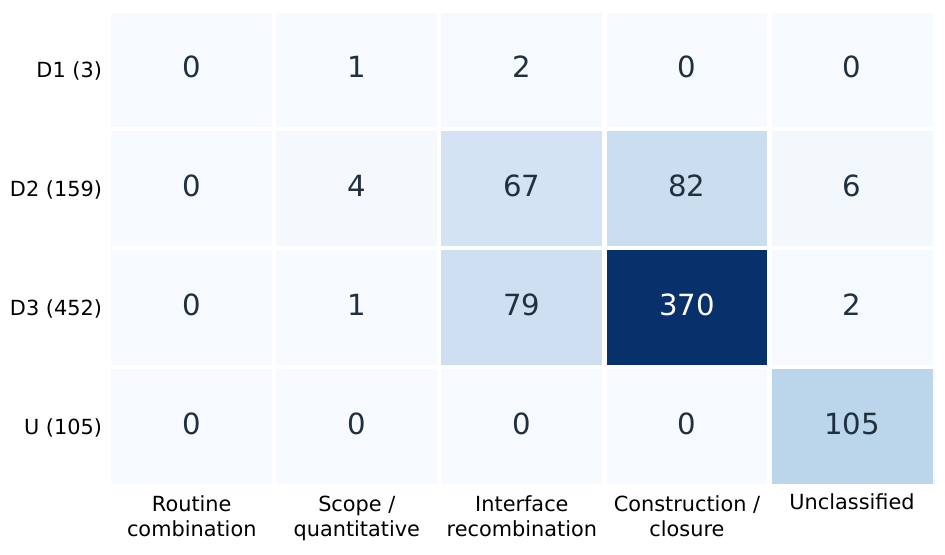}
\caption{Difficulty and dominant methodological contribution across all 719 manuscripts. Each record has one difficulty code and one dominant contribution type; U denotes unclassified difficulty or unclassified contribution in the respective dimension.}
\label{fig:cross}
\end{figure}

Manuscript counts and family-equal shares provide two observational scales. Family-equal weighting changes D3 from 62.9\% to 71.0\% and D2 from 22.1\% to 13.3\%. Research directions with many companion papers carry more weight in manuscript counts. Equal weighting reduces the influence of large families while retaining manuscript-level distinctions within each family. Related papers can also have different main claims, assumptions, and contributions, so the weighted distribution is not a classification of 372 independent mathematical achievements.

Methodological additions also occur in comparatively concentrated objectives: the two-scale arrangement for finite-cylinder approximation and tail control for midpoint lenses have definite roles. Smooth isometric immersion has a recognizable Nash-style correction structure, while its report leaves the global smooth closure steps undeveloped. Symmetric Mahler follows an analytic-to-geometric conversion and exposes a concrete connection from Stokes mass to feasible probabilities.

\subsection{Levels of Lean coverage and concrete gaps}

Of 372 result families, 242 provide public formalization scope notes, or 65.1\%. These families contain 475 manuscripts. Manuscript-level comparison distributes those 475 across core matches, partial matches, supporting results, unclear correspondence, and explicit exclusions.

\begin{table}[tbp]
\centering
\caption{Relationship of all 719 manuscripts to public formalization scopes.}
\label{tab:scope_counts}
\begin{tabularx}{\linewidth}{@{}>{\raggedright\arraybackslash}p{.25\linewidth}rrY@{}}
\toprule
Scope relationship & Count & Share & Interpretation \\
\midrule
Core conclusion matched & 295 & 41.0\% & Selected principal statement is listed in the scope. \\
Partial claims matched & 56 & 7.8\% & Only a direction, parameter range, or part of the principal claims matches. \\
Primarily supporting results & 19 & 2.6\% & Auxiliary or related results, including those from another manuscript; no main-claim coverage. \\
Unclear correspondence & 99 & 13.8\% & A family note exists but correspondence to this target remains undetermined. \\
No family scope note & 244 & 33.9\% & No public scope note for this family was available. \\
Core target excluded & 6 & 0.8\% & The note explicitly excludes the core target. \\
\bottomrule
\end{tabularx}
\end{table}

The all-length exact discrete Fourier transform and convolution have a separate uniform formalization target that includes scalar preparation. The same note excludes certificate extraction, search, and printer uniformization in the synthesis appendix. The switch-chain manuscript has connectivity, spectral-gap, and mixing claims within scope, while expected-polynomial-time exact uniform sampling is separately excluded.

The positive-semidefinite-rank manuscript for a matching matrix requires an exponential lower bound for every fixed positive shift. The scope instead gives a superpolynomial bound for the unshifted object and exact affine lifts. Both the parameter and growth rate differ. The sixth-symmetric-power Foulkes scope covers only a large-parameter range, leaving the finite remainder to be covered separately. Such cases are partial matches, even when the subject agrees.

Uniqueness in Bogomolov--Pop reconstruction does not establish that every admissible data isomorphism comes from a field isomorphism. An interval as the spectral set of the two-dimensional Anderson operator does not establish atomic spectral measures or completeness of eigenfunctions. Construction of a candidate ring for the small Cohen--Macaulay module problem becomes a counterexample only after exclusion of the required modules.

A family note can contain several targets. In two-way automata research, one paragraph excludes a one-way liveness result while a subsequent independent paragraph explicitly includes it. The liveness target is included under its own explicit statement. The generalized star-height note explicitly says that a bound of three covers the related bounds of thirteen and four. The recorded scope comparison concerns correspondence at the level of the numerical existence claims; the individual steps of the three constructions are outside this statement-level comparison.

The ZFC core target of the eventual-categoricity manuscript is explicitly excluded by the related scope note, providing definite negative scope evidence. For manuscripts such as Milne rationality that lack a family note, coverage is unknown from these materials.

Table~\ref{tab:formalization} compares the original objectives with the selected formalization statements and identifies the mathematical tasks remaining outside those statements.

\begin{table}[tbp]
\centering
\caption{Representative formalization differences and mathematical tasks remaining outside the selected target.}
\label{tab:formalization}
\begin{tabularx}{\linewidth}{@{}YYY@{}}
\toprule
Original claim & Selected formalization scope & Remaining mathematical task \\
\midrule
Bogomolov--Pop reconstruction & Uniqueness of reconstruction & Show every admissible data isomorphism is induced by a field isomorphism. \\
At most three mutually unbiased bases in dimension six & Family size at most five & Exclude arbitrary families of four bases. \\
High-temperature SK cutoff, $\beta<1$ & Discrete ratio cutoff for $\beta<1/2$ & Extend the temperature range, identify the location, and connect time scales. \\
Pure point spectrum for two-dimensional Anderson & An interval as spectral set & Prove atomic spectral measures or completeness of eigenfunctions. \\
Strictly convex $C^1$ boundary in planar first-passage percolation & Differentiability and $C^1$ boundary & Exclude boundary line segments. \\
Small Cohen--Macaulay module counterexample & Construction of a candidate ring & Exclude every nonzero finitely generated maximal Cohen--Macaulay module. \\
SK ground-state limit for QAOA & Parisi value and Gaussian approximation & Connect circuits, deterministic parameters, and the order of limits. \\
Bernoulli critical dimension exactly seven & A nonflat example in dimension seven & Classification in dimensions at most six, regularity, and dimension reduction. \\
\bottomrule
\end{tabularx}
\end{table}

\section{Discussion}

\subsection{Interpreting the reported distributions}

The census indicates that methodological contributions often occur within mature theories: tailoring auxiliary quantities, preserving decisive properties through transformations, or keeping estimates and parameter choices effective in a limit. A simple opposition between combination and originality misses the mathematical work needed to connect established tools. A more explanatory unit is a step with explicit inputs, outputs, and added proof obligations. Style comparison should retain this granularity; Nash-style oscillation and Gowers-style density increment do not become one strategy merely because both involve iteration.

Report information density affects the coded content: 105 manuscripts have unclassified difficulty and 113 have unclassified contributions. Which derivations a report selects and exposes affects the work that can be recognized. The collection is organized around research achievements and their reviews, and the I/M frequencies describe that corpus.

The zero count in the routine-combination category is not evidence that routine reasoning is absent from the manuscripts. Coding assigns one dominant category, and the source collection and reports may preferentially foreground difficult objectives and distinctive steps. The number 452 appearing in both the D3 and M margins does not imply identical sets: the displayed cross-tabulation contains 370 records in their intersection. Difficulty and contribution should therefore be interpreted separately. Their definitions also overlap: cross-theoretical construction and infinite processes contribute to D3, while construction and closure contribute to M. Their association is partly built into the codebook and cannot be treated as independent evidence of innovation.

\subsection{Limitations and threats to validity}

The evidence has several distinct limits. First, report-based coding can inherit omissions, persuasive framing, and errors from the reports themselves. Second, a single AI-assisted workflow does not provide independent inter-rater reliability, and no reliability coefficient is asserted. Third, companions within a family share objectives and proof ingredients; neither raw counts nor reciprocal-family weighting produce independent mathematical achievements. Fourth, formalization-scope correspondence is a textual statement comparison: it does not establish that a repository compiles, that its axioms are acceptable, or that all informal assumptions and dependencies are represented. Fifth, the aggregate-only package prevents reclassification, sensitivity analysis, and auditing of the individual source passages. Finally, style analogies do not establish historical influence, originality, or human-level mathematical ability.

Difficulty and contribution codes arise within one AI-assisted workflow; independent calibration of boundary categories by mathematical experts is a subsequent task. Stepwise review of the original proofs, historical priority, and the complete dependencies of formal proofs are further research tasks.

Future work should fix versions, input scope, quantifiers, and scoring rules, obtain judgments without exposing a model to other opinions, and compare difficulty, contribution type, and decisive reasons. Domain experts should examine substantive disagreements. Evaluation should include both label agreement and mathematical errors in explanations, particularly confusion between local and universal, conditional and unconditional, distributions and generation, or spectral sets and spectral types. Model names, versions, and prompts should be reported with the experiment.

\subsection{Reproducibility priorities}

A reproducible extension should release a version-pinned inventory of the 719 manuscript identifiers and their 372 family assignments; the report passages supporting each label; explicit coding decisions for ambiguous cases; model identifiers, prompts, and revision history; and code regenerating every table and figure. Formalization comparisons additionally require scope-note paths and versions, the informal and formal target statements, and a record of whether proof dependencies were inspected or executed. Independent expert review should precede claims of validated correctness or historical novelty.

\section{Conclusion}

The reported analysis of 719 reviews identifies structural compatibility, full-range control, critical precision, and infinite processes as recurring themes in the reported cases. Interface recombination and construction or closure mechanisms occur in 148 and 452 records, respectively, often within established proof strategies. The 42 named comparisons further show how strategic resemblance can coexist with added mechanisms. Public scopes match selected core conclusions for 295 manuscripts; the other records concern partial coverage, supporting results, unclear correspondence, absent family notes, or explicit exclusions.

\section*{Data Availability Statement}

The official catalogue, manuscripts, and formalization materials are accessible through the public sources in the references. The manuscript-level annotations, source report compilation, and original reproduction code are not included in the present source package. The package contains the manuscript, bibliography, and the two aggregate figures. Reported counts are retained from the underlying analysis; only their aggregate arithmetic is independently checkable here. A version-pinned dataset and public archival location remain necessary for full reproducibility.

\section*{AI Assistance}

The underlying content coding was AI-assisted. AI assistance was also used for manuscript organization, language revision, and consistency checks. The specific role and configuration of Ziyor require the documentation identified in Section~\ref{sec:ziyor}. These general uses of AI are not all attributed to Ziyor. Independent expert verification of the mathematical assessments and final author approval are not implied by these uses.

\bibliographystyle{plainnat}
\begingroup
\fontsize{9.5}{11.4}\selectfont
\bibliography{references}
\endgroup
\end{document}